# Nova Puppis 1942: Gordon Ellis’s Remarkable Observation from North Wales

**Jeremy Shears**

## Abstract

The discovery of Nova Puppis 1942 (CP Puppis), one of the brightest novae of the twentieth century, provides a striking example of the contribution made by amateur astronomers to the study of transient celestial events. In November 1942, Gordon Ellis, observing from Llandudno Junction in North Wales, independently discovered the nova while engaged in his regular observing activities. This paper reviews the circumstances of Ellis’s observation and the subsequent reporting of the discovery, setting it in the context of other independent observations and the difficulties of communication during the Second World War. It also examines Ellis’s life.

## Introduction

Perhaps it is every amateur astronomer's dream to experience the unexpected delight of stumbling across a new comet or nova while observing something else. But that is exactly what happened to the young Gordon Ellis (Figure 1) of Llandudno Junction, North Wales, in November 1942. Using a 4-inch (10 cm) refractor to observe star clusters low in the southern sky before dawn, he noticed a star that was absent from his charts. It proved to be Nova Puppis 1942, now known as CP Puppis, one of the brightest novae of the twentieth century.

Ellis later described how he had been using his telescope to observe star clusters in the southerly Milky Way when he noticed a star that was not shown on his charts. He estimated it at about magnitude 3 and, after checking its position against *Norton's Star Atlas*, recognised that he was probably looking at a nova. He telephoned the observatories at Greenwich and Bidston, at Birkenhead, to report his observation.

However, it later transpired that Ellis was by no means the first person to see the nova. That is credited to Bernhard Dawson who, unbeknownst to Ellis, had already discovered it at La Plata, Argentina, four days earlier. Over the next days, other independent discoveries emerged from the USA, Japan and Europe. The different reports illustrate the difficulties of communicating astronomical discoveries during the Second World War.

This paper considers the circumstances surrounding Gordon Ellis’s remarkable discovery.

## Gordon Ellis, a biographical sketch

Gordon Ellis was born at Wallasey on the Wirral on 21 February 1918. His parents were Rupert, who owned a funeral business called ‘Undertakers Requisites’ and Elsie, who had been a suffragette. There was an older brother, Don. They lived at 10 Mossy Bank Road in the Egremont district of Wallasey. Though Gordon was the only given name on his birth certificate and on his baptismal record (1), he was generally known from an early age as ‘Tony Ellis’ (2). Accounts of his discovery used the name Gordon, and we shall refer to him as such in this paper.

Gordon was interested in the stars from an early age. Whilst at school, ‘he saw a new star in the constellation of Hercules. He reported it to Greenwich, but it had been noted a few hours earlier’. (3) This was Nova Herculis 1934, DQ Her, which was discovered on 13 December 1934 by J. P. M. Prentice, Director of the BAA Meteor Section. In 1940, according to his family, (3) Gordon also made the first UK observation of Comet C/1940 R1 Cunningham which was discovered on 5 September 1940 by the American astronomer Leland E. Cunningham at the Harvard College Observatory. It reached third magnitude.

Gordon completed his schooling at Liscard High School in Wallasey, where he excelled academically. It was expected that Gordon and his older brother Don would take over the funeral business from their father, but Gordon had no wish to do so. The family report that he won a scholarship to Cambridge University, but turned it down because he wanted to be a fisherman due to his love of the outdoors. He bought two fishing boats, one called Nellie (Figure 2), and a smaller boat called Comet. (3)

At the outbreak of the Second World War, the twenty-one year old Gordon was eligible for military service, but was declared medically unfit by the Army. Instead, throughout the War he continued his occupation as an inshore fisherman. He lived at Bryn Pydew (Figure 3), a small village to the east of Llandudno Junction in North Wales, where he moved in 1939 (4). He lived with his mother in a cottage called Blodfryn and sold fish in the neighbourhood (Figure 4).

During the war, inshore fishing in North Wales operated under strict coastal defence controls, fuel rationing, and security blackouts, yet it played a vital role in supplementing wartime food supplies as deep-sea trawling grounds in the North Sea became heavily restricted or mined. Moreover, fresh catches served as a vital, unrationed supplement to wartime food rations for coastal residents.

In 1942, the year he discovered Nova Puppis, life around Llandudno Junction was shaped by the demands of the Second World War. The railway junction was an important transport hub, while nearby Llandudno had been transformed from a tourist destination by the arrival of government departments and military personnel; many hotels had been requisitioned for official use, and wartime restrictions affected travel and everyday amenities. The wider Conwy area was also involved in the war effort, with military training taking place on the Great Orme. Major engineering work was under way at Conwy Morfa, a spit on the south side of the River Conwy estuary, to design, construct, and test prototype floating breakwaters that would become the D-Day Mulberry Harbours. It was against this backdrop of national uncertainty and disrupted civilian life that Gordon Ellis lived as a fisherman and made his astronomical observations.

Besides astronomy, Gordon's other passion was entomology. The countryside around Bryn Pydew is rich in wildlife. Today the area is a designated Site of Special Scientific Interest. It is also home to North Wales Wildlife Trust’s Bryn Pydew Nature Reserve, formerly a limestone quarry. Gordon documented many types of butterflies in the area, such as the Silver-studded Blue which is found predominantly on heathland, coastal sites, and limestone grassland, but today is in steep decline. He amassed a large collection of butterflies, and was well known throughout the area for his extensive knowledge in this field. He was frequently invited to give talks and write articles on the topic. His work on the butterflies of North Wales is documented in the proceedings of the Llandudno, Colwyn Bay and District Field Club. On 29 March 1949, he gave a talk on the butterflies of the district at Llandudno Library (5). He became Fellow of the Royal Entomological Society (FREntS) in 1944.

In October 1948, Gordon married Joan Marion Moore at Saint Cystennin's church in Llangwstennin about 2 km from Bryn Pydew. Joan, born 11 January 1922, was about four years younger. Originally from Horsforth, Leeds, in 1940 she joined the Women’s Land Army, a civilian organisation that mobilised women to work in agriculture and forestry, replacing men who had been conscripted into the military during the War. Initially she worked on a farm at Thirsk, she then moved to a hostel at Dishforth, and then to another farm at Norton-Le-Clay where she performed general farm duties. Unfortunately, a tractor accident led to a hospital stay and three months’ convalescence at Torquay. She returned to work as a forewoman in charge of 30 ‘land girls’ until the end of the war and was released from service in 1947. (6)

The newlyweds moved into Blodfryn cottage at Bryn Pydew whilst Gordon’s mother relocated to Llandudno. Later the couple set up home in the Craig-y-Don district, close to Llandudno’s seafront (7). Gordon gave up his fishing boats and instead pursued a career as a winkle picker, collecting winkles twice a day along the coast from the Conwy estuary to Abergele. This was cold and challenging work, especially when the right tide conditions occurred at night. He generally collected a hundredweight (~50 kg) on each tide, but at exceptionally low tides this could double. Some of the shellfish were sold locally with the bulk going to London. He also dug for fishing bait in the Conwy estuary which he sold to anglers. (8)

Gordon and Joan had two children. Philip Charles was born on 1 August 1949 followed by Mary Louise on 8 June 1955. Soon the family began to think about migrating to Australia, which they saw as a land of opportunity (8). For Gordon, however, one of the main attractions was especially compelling: the prospect of observing the southern skies through his telescopes. Thus, with just two telescopes, some toys and very little money, the Ellis family became ‘Ten Pound Poms’ under the Assisted Passage Migration Scheme. They departed the UK on the steamship Fairsky on 31 March 1959 heading for Melbourne and a new life Downunder.

Disembarking five weeks later, they were accommodated in a transit hostel in Melbourne which they did not like at all. Soon Gordon flew to Tasmania to see if this would be a suitable place to set up home. He returned to the hostel full of enthusiasm and before long they were aboard the ferry Taroona heading towards their new home. They settled at Blackmans Bay, just south of Hobart. Gordon worked as a lab manager in the Chemistry Department of the University of Tasmania in Hobart. (3)

According to his daughter, Louise, Gordon continued his passion for astronomy in Australia. She recalls a large telescope mounted in their garden from where he ‘enjoyed great views of the Milky Way as there was virtually no light interference’. (3) He joined the Astronomical Society of Tasmania.

Occasionally his accounts of the southern night skies were published in the North Wales Weekly News to which he subscribed (Figure 5). (9) He described his view of the occultation of Venus by the Moon on 5 July 1962. (10)

Gordon also kept up his interest in entomology. He accumulated an extensive collection of endemic Tasmanian butterflies and other Australian butterflies & moths. He was particularly interested in studying the divergence in the same species in different habitats. In later years he became greatly concerned about the diminishing populations of butterflies in many areas in Tasmania due to habitat loss. (3)

After Gordon died, his Tasmanian butterfly collection was donated to the Tasmanian Museum & Art Gallery. His broader Australian collection was donated to the Australian National Insect Collection in Canberra.

As well as being a keen gardener, Gordon continued his love of the sea and fishing. He owned a clinker dinghy which he often took into the D’Entrecasteaux Channel south of Hobart to catch fish for the family. He frequently took the family on trips to the rugged Tasman Peninsula, where they collected winkles for dinner, noting how much larger the Tasmanian variety were compared to those in North Wales. (3)

After retirement, Gordon and his wife Joan bought a small cottage in Kuranda, a mountain village near Cairns, North Queensland, mainly to study tropical butterflies. They lived there in the late 1970s and 1980s for six months of the year avoiding the cold Tasmanian winters. He enjoyed observing the night sky (Figure 6) and wrote regular astronomical columns for the Cairns Week and Cairns Post newspapers during this time.

Gordon died on 10 April 1983, aged 65. His will provides further evidence of his continuing personal interests through its references to his butterfly collection and telescope. (11) A photograph taken of him and Joan at their daughter’s (Joan) wedding in 1975 is shown as Figure 7.

## Gordon Ellis’s nova discovery and early BAA observations

During the War, Gordon liked nothing better than observing with his portable telescope which he set up in the vicinity of his Bryn Pydew home (Figure 8). From his hilltop location 400 feet (122 m) above sea level he enjoyed dark skies and an unobstructed view to within a degree of the local horizon.

On the morning of Friday 13 November 1942, he rose early to commune with the stars before a planned fishing trip, as he did regularly. He noted that the ‘atmospheric conditions were superb’ allowing him to enjoy the clusters and busy star fields in Monoceros, low on his southern horizon, with his 4-inch (10 cm) refractor. In the report he sent to F.J. Sellers, BAA President 1940-42, he wrote: (12)

‘At 4.25 G.M.T. this morning….I noticed a stellar object of, I think, mag. 3. It was hard to estimate this owing to declination. I consulted *Norton's Star Atlas* and charted the position as:

10° S. of ρ Puppis and forming an equilateral triangle with that star and η Canis Majoris; also an isosceles triangle with ρ Puppis and k (not kappa) Puppis. It formed the most southerly apex of the above triangles and seemed close to the 6th mag. Star marked R.S.’

Ellis telephoned the Royal Observatory Greenwich and the Bidston Observatory (which was only 4 km from his former home in Wallasey) to report his discovery along with its approximate position.

BAA *Circular* No. 231 (Figure 9) was issued on 14 November 1942, announced the discovery of Nova Puppis (13). The *Circular* also noted that a telegram dated 13 November arrived from Lund (14) announcing a nova of magnitude 2 discovered by Finsler and Nakahara, after Ellis’s message. Thus, news of other observations of the nova was already beginning to reach Britain, but the reports were arriving through different channels and at different times.

F.J. Sellers summarised the circumstances surrounding Ellis’s discovery and early observations by BAA members in the December 1942 edition of the *Journal*. (12)

Will Hay (1888 – 1949) was the first to provide confirmation on the morning of 14 November at 04.15 nearly 24 hours after Ellis’s observation. Presumably he was notified directly as the BAA *Circular* was yet to be issued. He noted that the nova ‘was only just clear of my southern horizon….. The sky overhead was quite clear and transparent, there was considerable haze low down, but the Nova was easily visible to the naked eye. It is difficult to estimate the magnitude of a star so low down in the sky. Through the haze it appeared to be mag. 3.5 but it was no doubt much brighter than that’. (12)

Henry Wildey (1913 – 2003) was able to see the nova with the naked eye in the morning of 17 November, at 04.30, from the top of Parliament Hill, Hampstead, ‘when, in spite of cold and wind, there was perfect visibility for a spell of about 15 minutes’. (12) He reported that it was about magnitude 3.

Wildey went on to note that this ‘is indeed such a difficult object that it is remarkable to think that it should ever have been discovered from this latitude, and I am sure Mr. Ellis is to be complimented on his find’. (12)

Will Hay looked for the nova again on the morning of 22 November between 03.45 and 04.10. This time he could not see it with the naked eye, though he managed to glimpse it in binoculars. He had better views in a 4 cm refractor which allowed him to estimate its brightness as between magnitude 4 and 5.

Hay’s next opportunity to see the nova was the morning of 24 November after 03.30. He found it with his 3-inch (7.5 cm) Cooke refractor and he ‘was surprised to see that it had turned very reddish in colour. Fancying this might be due to the atmosphere, I searched for and soon found other faint stars at about the same altitude, and they were quite normal without any trace of redness. Returning to the Nova again, there was no question about its redness. I should hesitate to estimate the magnitude of a red star, but, at a rough guess, the Nova is now no brighter than mag. 5.’ (12) It is not uncommon for novae to appear reddish in colour if there is strong H$\alpha$ emission.

Sellers concluded his note in the *Journal* by stressing the difficulty of Ellis’s discovery observation. He went on to extend his congratulations, as well as those of the BAA, to Ellis, who was by then a member-elect of the Association. Sellers had himself proposed Ellis for membership (15) and he was formally elected on 31 March 1943. Ellis was also elected Fellow of the Royal Astronomical Society on 11 February 1944. (16)

The discovery clearly caught public attention at a time when good news stories were especially sought. Newsreel footage, produced in the inimitable style of the period and appropriately titled ‘Bright and Breezy’, relates the story of his discovery of the nova and shows Gordon setting up his telescope. (17) The BBC broadcast a radio play for schools which was written by Gerald Barry about Gordon’s love of astronomy from a very early age and featuring his discovery of the nova. ‘Night Thoughts of a Country Lady’, a book published in 1943 by Edith Oliver (18), features a chapter about Ellis’s discovery. (3)

## How high was the nova above Ellis’s horizon?

As highlighted by F.J. Sellers in his note in the *Journal*, Gordon Ellis’s discovery was truly extraordinary as it was made under particularly challenging circumstances. Using the modern coordinates of Llandudno Junction, (19) together with the J2000 coordinates of CP Pup, RA 08 h 11 m 46.0634 s, Dec. −35° 21 ′ 04.986 ″ (20), and precessing them to the date of observation, its geometric altitude at 04:25 UT on 13 November 1942 was only about 1.25°, before allowing for atmospheric refraction.

Atmospheric refraction might have raised the nova's apparent altitude by roughly 0.35° (21). Its apparent altitude might therefore have been about 1.6°, although the actual refraction would have depended on the temperature, pressure and atmospheric conditions close to the horizon.

The 122m elevation of Ellis’s observing site might also have helped by lowering his local horizon by 0.35°. Thus, his hilltop elevation might have given about 0.35° of additional horizon clearance (22), giving a total apparent altitude of almost 2°.

Another factor working in favour of Ellis’s discovery was that CP Pup was approaching culmination when he observed it at 04:25 UT. At its meridian transit at about 04:58 UT, its altitude would have further increased by approximately 0.3°. Ellis does not record for how long he observed the nova, but given he needed to consult his star atlas, and doubtless several times comparing his view through the telescope to that printed in the atlas, it is likely to have been over a period of several minutes.

Whatever the precise altitude of the nova at the time, Ellis’s observation was remarkable. CP Pup lay not far above above his horizon, where atmospheric extinction would have made it difficult to see and its brightness difficult to estimate. The favourable conditions pertaining at the time, which he described in his report, the nova approaching culmination, and its proximity to maximum brightness, must all have helped. But good fortune alone does not explain the discovery: Ellis also recognised that the unfamiliar star deserved further investigation.

Many years later he was asked by a newspaper reporter how he came to be the first to discover the nova. He replied modestly: ‘Just because I happened to be about at the right time’. (8)

The author visited Bryn Pydew in October 2026 and was able to locate the cottage where Gordon lived, Blodfryn. The property has recently been extensively remodelled and extended. It is currently a holiday let, though the basic outline of the original cottage can still be seen (Figure 10). The area around the cottage, and Bryn Pydew more generally, is very hilly with few suitable places to set up a telescope. Moreover, given the size and weight of his telescope and tripod, it is unlikely he would have wanted to carry it far. There is, however, an open grassy area across the road opposite the cottage which is the most likely place from which Gordon set up his telescope and is consistent with the views in the contemporary newsreel coverage (17). This overlooks the Conwy Valley yielding a very low horizon to the south (Figure 11). To the west of the field the land rises sharply to a summit upon which the Bryn Pydew Obelisk is located. This is a 64-foot (20m) modern brick and stone obelisk constructed between 1992 and 1993, well after Ellis lived there (23).

## Dawson’s earlier discovery of the nova at La Plata

As already noted, Gordon Ellis was not the first person to see Nova Puppis 1942. That distinction belongs to an American-born astronomer who had settled in Argentina and become a citizen, Bernhard H. Dawson (1890 – 1960), residing at La Plata, Argentina. Dawson spotted the nova four days before Ellis.

Dawson was born in Kansas City, Missouri, USA, and graduated from the University of Michigan in 1916. He went on to work at the La Plata Observatory. In 1933 he was awarded a Ph.D. by Michigan (24). His astronomical studies included southern double stars, variable stars, occultations, asteroids and comets.

On 8 November 1942, Dawson had finished work at the observatory for the day. Returning home, he went up onto the roof of his residence to scan the skies with his naked eyes. At approximately 23:30 local time (9.2 November UT (25)), Dawson noticed a bright star of approximately first magnitude (he formally recorded a visual magnitude of 1.2) that was absent from his available catalogues. He promptly returned to the observatory to report the object, sending a telegram to the Córdoba Observatory, Argentina, which in turn communicated the discovery to Harvard College Observatory. From there Harlow Shapley announced it to the wider astronomical community via *Harvard Announcement Card 637* (Figure 12). (26)

Back at the observatory, Dawson set about photographing the nova from which he measured an accurate position (25). Alexander Wilkens, head of the La Plata Observatory's Astrophysics Department, obtained spectra of the nova over the next hours. These spectroscopic observations are particularly valuable because such observations of a nova during the rise to maximum are rare.

Dawson received the inaugural D. B. Pickering Nova Award from the AAVSO in 1943 in recognition of his discovery. (27)

## Other independent discoveries

The BAA *Circular* of 14 November announcing Ellis’s discovery also conveyed news from Lund (14) that independent discoveries had been made by Paul Finsler in Switzerland (11 November (28)), and Chiaki Nakahara in Japan (11 November at 05.12am local time) (29).

Nakahara was a schoolteacher and variable star enthusiast (30). He reported his discovery to the Tokyo Astronomical Observatory which also received reports from other Japanese observers. Goro Kuroiwa and Teiju Kanamori also detected it in the early morning of 11 November. (30)

Kuroiwa was another keen variable star observer and was an independent discoverer of Nova Lacerta 1936 (CP Lac). Somewhat unusually, Kuroiwa made his discovery of Nova Puppis from a lavatory in the military barracks where he was stationed. He had been a student at the Astronomy Department of the Imperial University of Tokyo, but had failed the graduation examination. Unfortunately, the term of the draft deferment for scientific courses had expired. Thus, he ended up as an army conscript.

Kanamori discovered the nova while sweeping the grounds of a college for primary school teachers. He was another variable star observer and was celebrated in the Astronomical Society of Japan for making the largest number of variable star observations submitted to the Society in both 1928 and 1930.

Later, news emerged in Japan of another discovery by Kuniko Sofue, aged 19. (30) She observed the nova on 10 November 1942 at about 18:00 UT. She had a longstanding interest in astronomy and knew the constellations well. She was going on an excursion the next day, so she was darning her socks overnight in preparation. When she finished her work, she looked at the clear sky through a window, and noticed the new star. She sent note of her discovery via a special delivery letter, thus although she had spotted the nova before the other Japanese observers, at 03.00 am local time, news of her discovery was delayed. Nevertheless, Tokyo Observatory recognised her discovery as the earliest in Japan and she was presented with a slide rule as a reward by the Astronomical Society of Japan. Kuniko Sofue's contribution has later been commemorated by the naming of the minor planet (7189) Kuniko.

Reports also began to come in from US astronomers. The first was variable star observer, and AAVSO member, Ferdinand Hartmann of St. Albans, Long Island, who saw the nova on the morning of 9 November. Edison Pettit, at Mount Wilson Observatory, California, saw it the following morning (31), and A.D. Maxwell, at Ann Arbor, Michigan, on the morning of 11 December. (32)

Wartime restrictions and disruption to international communications help explain why several observers reported the nova independently as the news in many cases only slowly filtered through. To put matters into a global perspective, on 8 November 1942, allied forces launched Operation Torch, a massive amphibious invasion of French North Africa. It marked the first large-scale ground and amphibious cooperation between British and American forces in the European theatre.

## The light curve

A light curve of CP Pup covering the first 11 weeks of its eruption is shown in Figure 13. The maximum brightness depends on the dataset and passband used. Weaver (33), from his spectroscopic study, adopted a maximum of about magnitude 0.4 on 12 November 1942. Visual estimates made the same night, shown in Figure 13, range between magnitude 0.2 and 1.1, perhaps reflecting the difficulty in estimating the magnitude of a naked eye variable, with a range of comparison stars and inconsistent sequences.

To address the issue of observational scatter, a recent global study of novae by Strope et al. (34) took multiple observations and transformed them to a common photometric standard. This study placed the maximum of CP Pup’s eruption at $V = 0.7$ on November 12, making it the third brightest nova of the twentieth century, after Nova Aquilae 1918 (V603 Aql, magnitude -0.5) and Nova Persei 1901 (GK Per, magnitude +0.2).

The time of maximum light was only a few hours before Ellis’s discovery and again illustrates the good luck Ellis had with the timing of his observations. Ellis’s discovery observation is the red point in Figure 13; note his estimate is much fainter than others made at a similar time, probably due to the difficulties in making his observation, lack of available comparison stars, and lack of a calibrated sequence (he used comparison stars and magnitudes from *Norton’s Star Atlas*). Furthermore, he was not an experienced variable star observer.

Will Hay’s first estimate on the morning of 14 November was also around a magnitude fainter than estimates obtained elsewhere at a similar time, though he did comment on the difficult observing conditions at the time of the observation.

The nova’s rapid early decline was well illustrated by contemporary visual observations and reflected in Figure 13. Within a few days the nova changed from a brilliant naked-eye object to one that was becoming difficult to see. Dawson found that it had reached magnitude 6 about 24 days after his discovery.

The rapidity of the decline led CP Pup to be classified as a very fast nova. The global analysis by Strope et al. (34) gives $t_2$ = 4 days and $t_3$ = 8 days from the time for the nova to drop 2 or 3 magnitudes from maximum respectively (with $t_6$ = 114 and $t_9$ = 748 days). The same study also cites CP Pup’s light curve as being type S (for Smooth, having a power-law decline with no major fluctuations). The S class comprises the single largest fraction of novae at 38%.

Prior to the eruption, the progenitor was fainter than magnitude 17.8 (35), giving an eruption amplitude of more than 17.1 magnitudes, which is exceptionally large for a nova. Fritz Zwicky first detected the expanding nebular shell in 1955 with a measured diameter of about 5.6 arcseconds (36)

Today, CP Pup is still several magnitudes brighter than its pre-eruption state and is still revealing its mysteries.

A nova occurs in a close binary star system comprising a white dwarf and a companion star. The white dwarf accretes material from its companion, and when sufficient hydrogen-rich material has accumulated on its surface, it triggers a thermonuclear runaway, producing the dramatic brightening we observe as a nova eruption. One of the outstanding problems concerning CP Pup is the orbital period of the white dwarf and its secondary star. White et al. (37) found a photometric period of 0.06834(7) day (1.6 h), which some maintain is the orbital period (38) (39). If true, this would be one of the shortest periods of the known classical nova.

On the other hand, others suggest that the photometric period might be the white dwarf spin period (40). Warner (41) suggested CP Pup might be a magnetic system of the type known as an intermediate polar, in which the white dwarf primary has a moderate magnetic field which leads to disruption of the inner part of its accretion disc, directing material from the inner disc along magnetic field lines towards its magnetic poles. X-ray observations also point to the white dwarf being magnetic and likely to be an intermediate polar (42), though this classification is not universally supported (e.g. Bruch (38)).

Later work has not resolved the orbital period issue completely. Recent TESS observations (43) show a complicated range of periodicities between approximately 0.059 and 0.070 d, encompassing the principal periods reported in earlier studies.

The TESS observations have also revealed short-lived brightenings in CP Pup. These events have prompted discussion of whether the system might exhibit phenomena known as micronovae, in which localised thermonuclear events occur on a magnetic white dwarf (43). The interpretation is not yet established, but these continuing observations demonstrate that CP Pup is not simply an historical nova whose scientific interest ended when its eruption faded.

## Conclusion

The discovery of Nova Puppis 1942 illustrates both the challenges of observing and reporting a transient astronomical event during wartime and the valuable contribution made by amateur astronomers. Although Gordon Ellis was not the first person to see the nova, his observation from North Wales was a truly remarkable achievement, given its very low altitude above his horizon. His prompt recognition of the object and efforts to report it also ensured that his observation became part of the historical record.

The subsequent observations of CP Pup have helped astronomers to understand its rapid decline, its unusual properties and the physical processes at work in this fascinating nova. Yet, despite decades of study, questions remain about its orbital behaviour and the mechanisms responsible for some of its short-lived brightenings. CP Pup is a reminder that an old nova can continue to present interesting problems for modern astronomy.

Ellis’s story is also worth remembering in its own right. His discovery emerged from the regular observing activities of an amateur astronomer working far from the major observatories, under difficult circumstances in the early hours of a cold November morning. Reconstructing the event restores a little of the human story behind the astronomical record and recognises Ellis’s place in the history of Nova Puppis 1942.

## Acknowledgements

I am enormously grateful to Louise Watts (née Ellis), Gordon’s daughter who lives in Tasmania, for providing details about her father and sharing photographs from the Ellis family collection. Many thanks to Joanne Huxley, Curatorial Officer – Documents and Research, Cultural Heritage, Tasmanian Museum and Art Gallery, for putting me in touch with Louise. I thank James Dawson for tracking down important information about the life of Gordon Ellis, including that which led me to Joan Watt. Kate Bond (Assistant Archivist, RAS) kindly provided details of his RAS Membership and obtained articles from local newspapers mentioning him. This research made use of the BAA VSS Database, the AAVSO International Database, the NASA/Smithsonian Astrophysics Data System, the AAVSO Variable Star Index, and the SIMBAD Astronomical Database operated through the Centre de Données Astronomiques (Strasbourg, France).

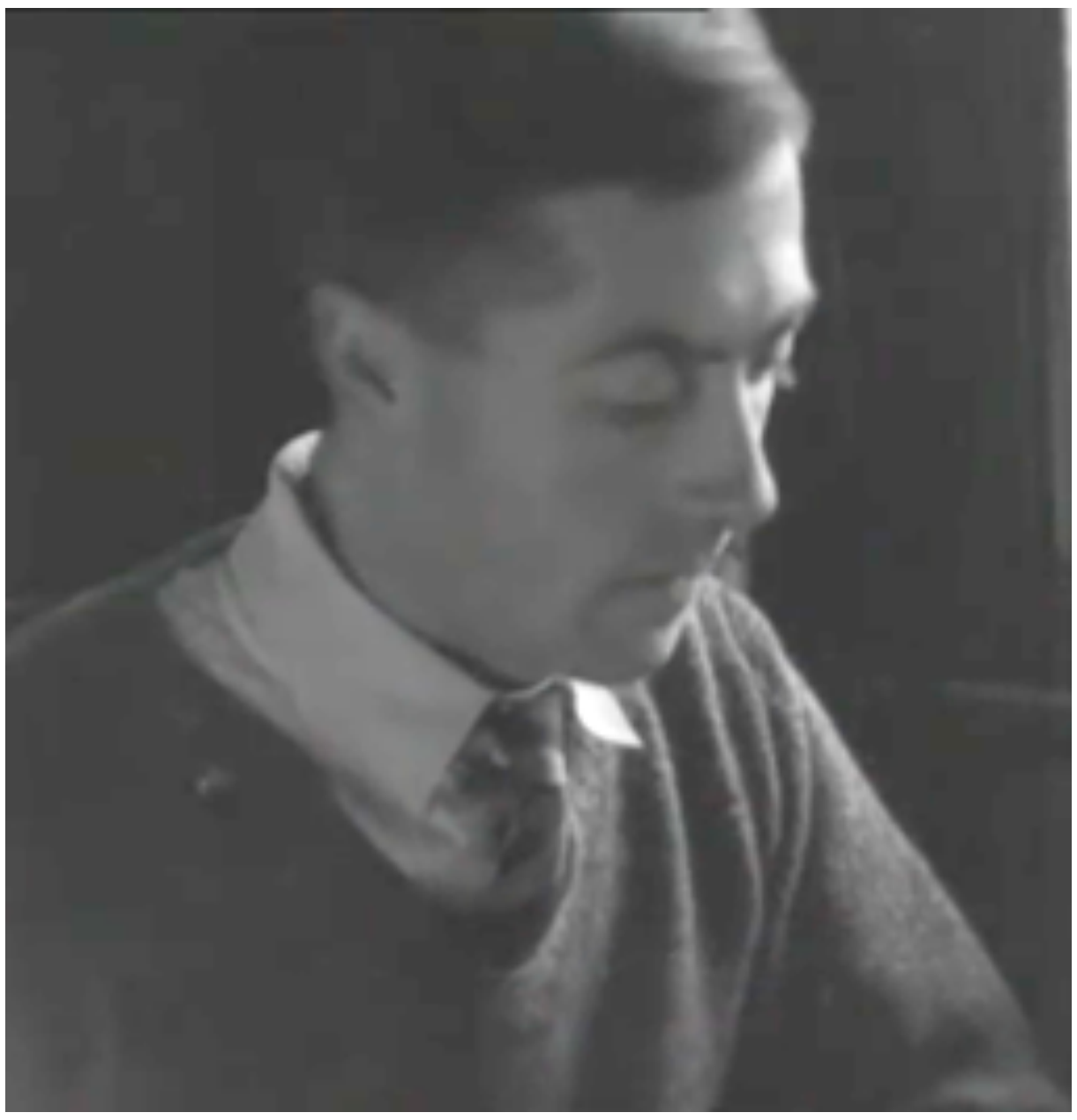

**Figure 1: Gordon Ellis in 1943** (Ellis family collection)

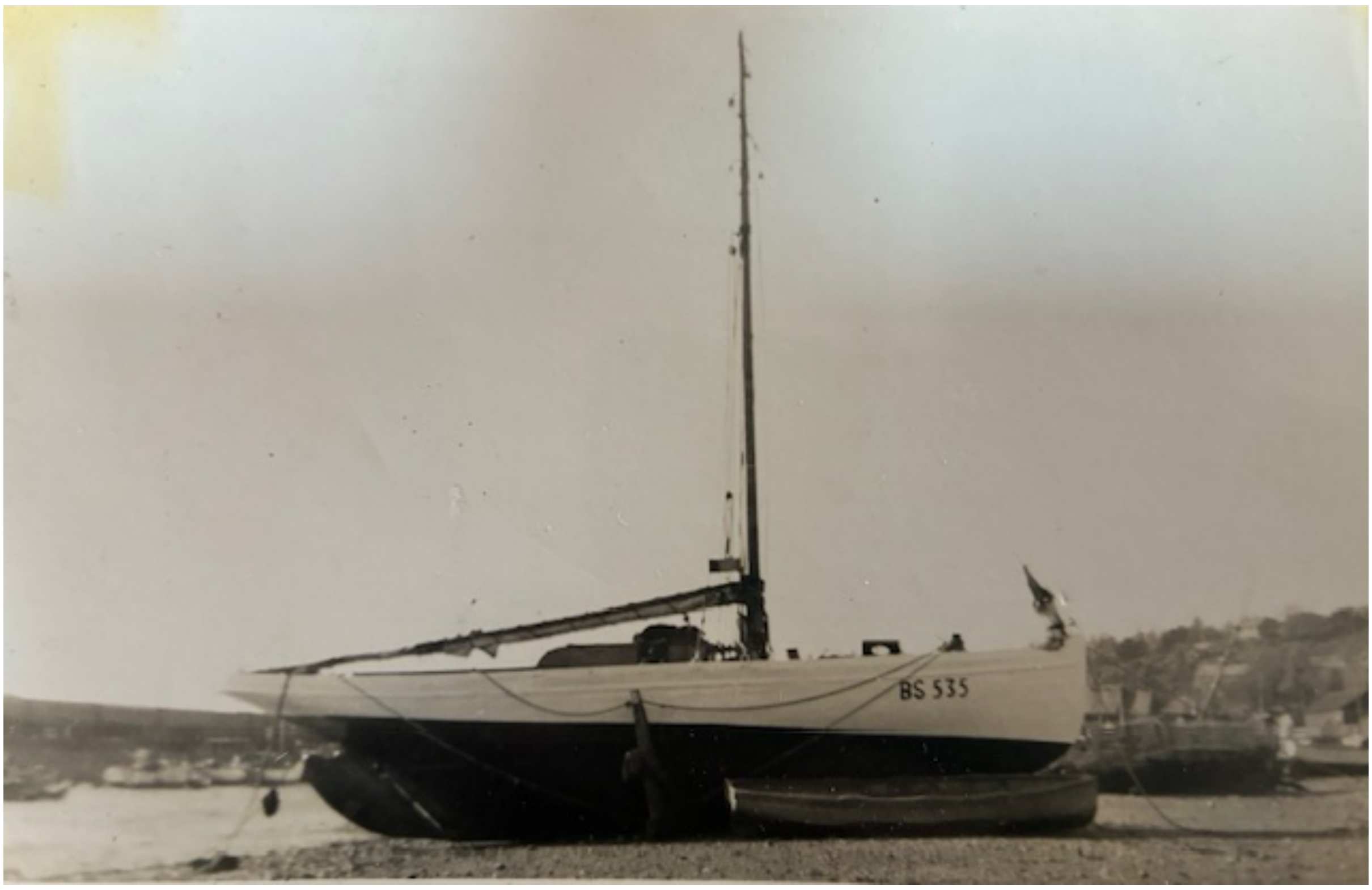

**Figure 2: Ellis’s trawler, ‘Nellie’, 1940** (Ellis family collection)

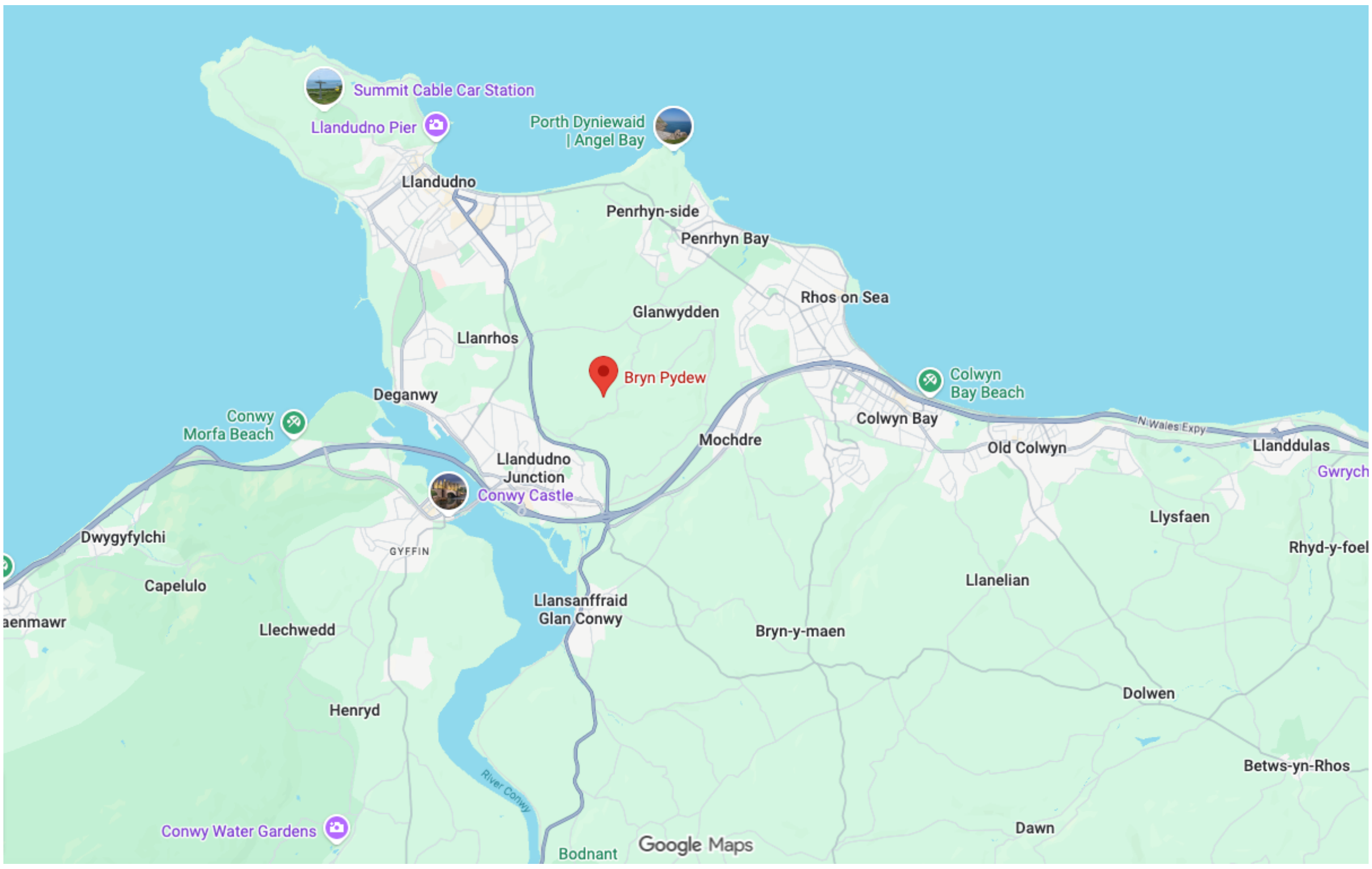

**Figure 3: Location of Bryn Pydew, near Llandudno Junction, North Wales** (Google Maps)

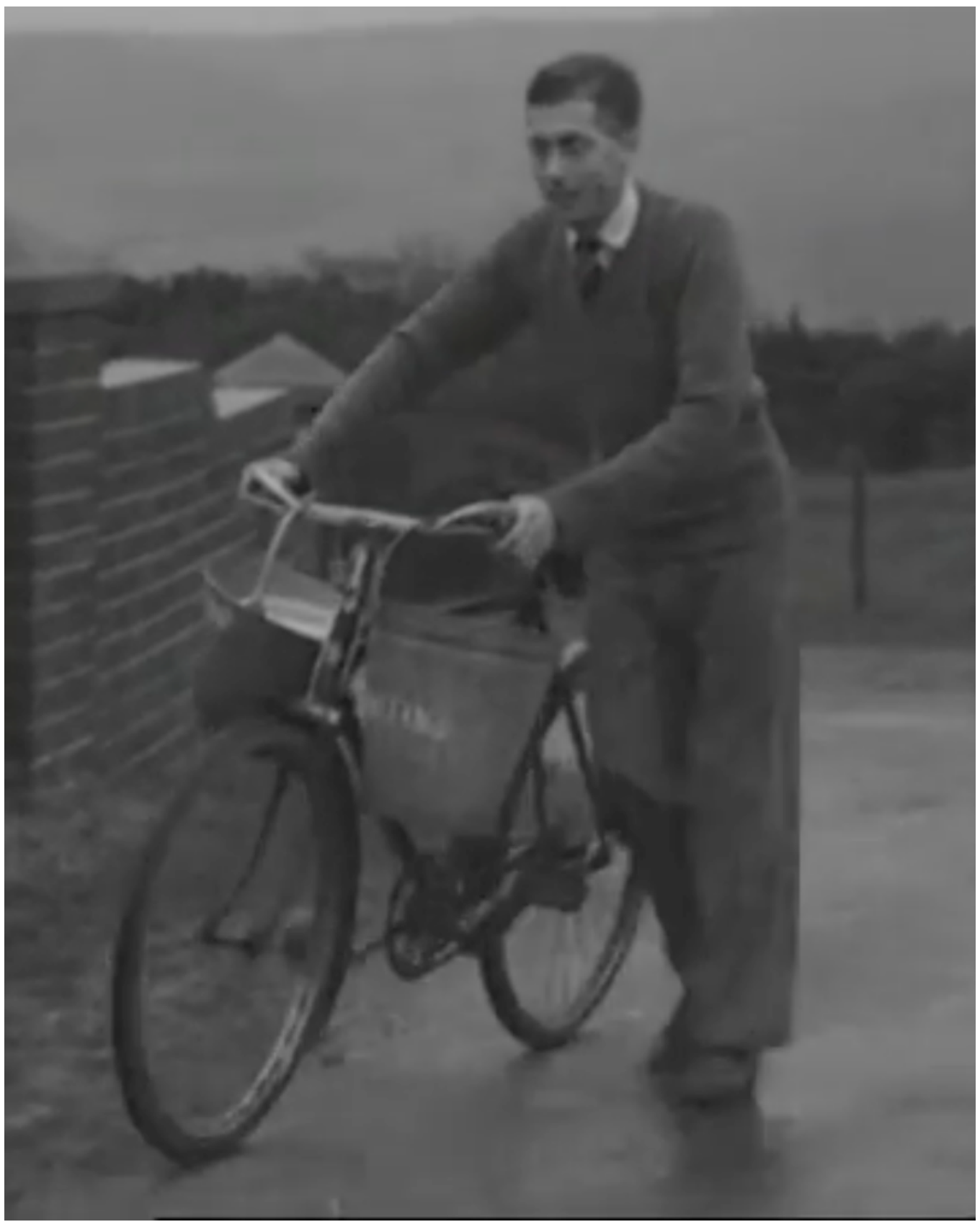

**Figure 4: Ellis and his bicycle with buckets of fish in 1943** (Ellis family collection)

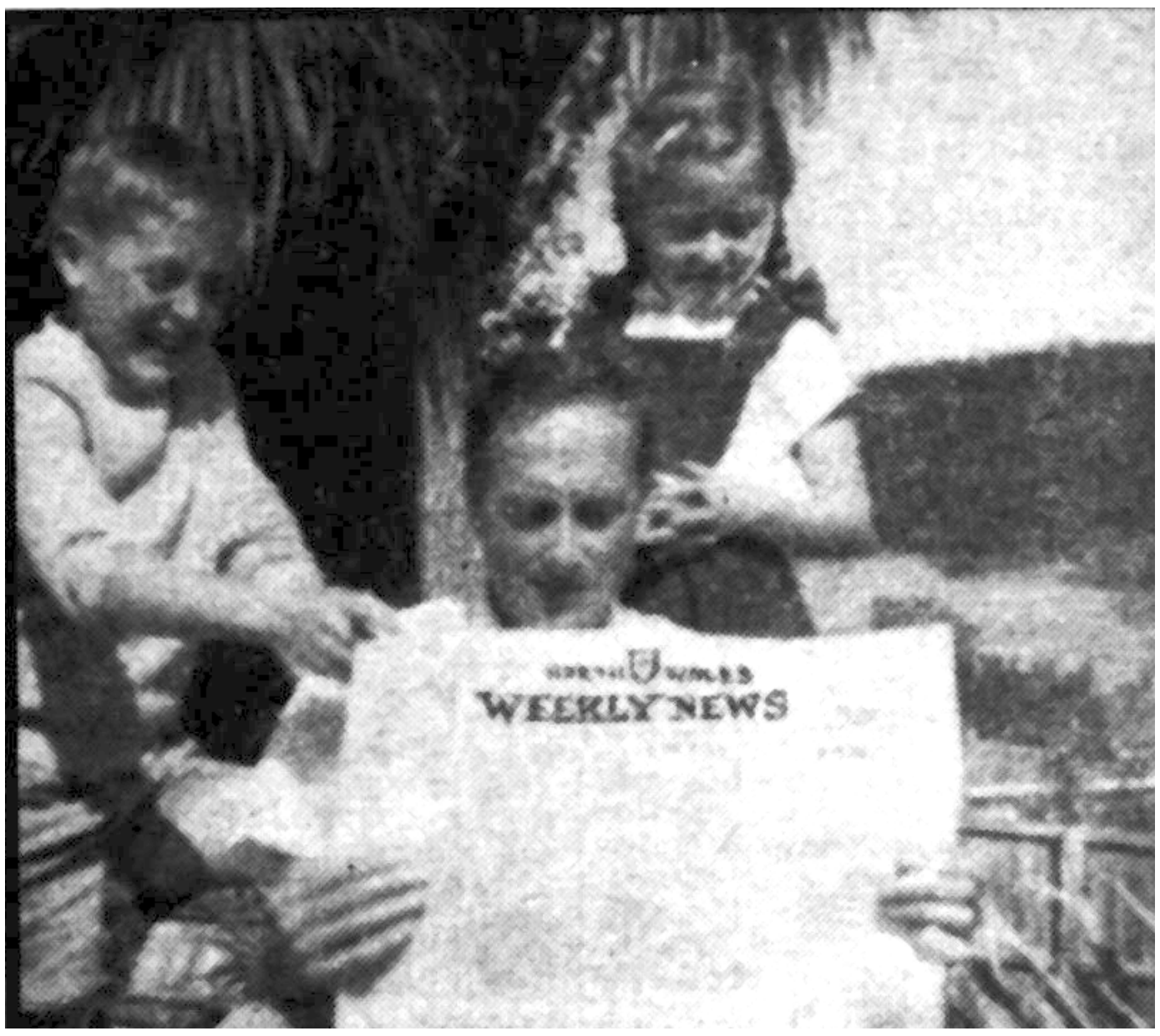

**Figure 5: Gordon Ellis with son, Philip Charles, and daughter, Louise in Tasmania, 1961** (North Wales Weekly News (9))

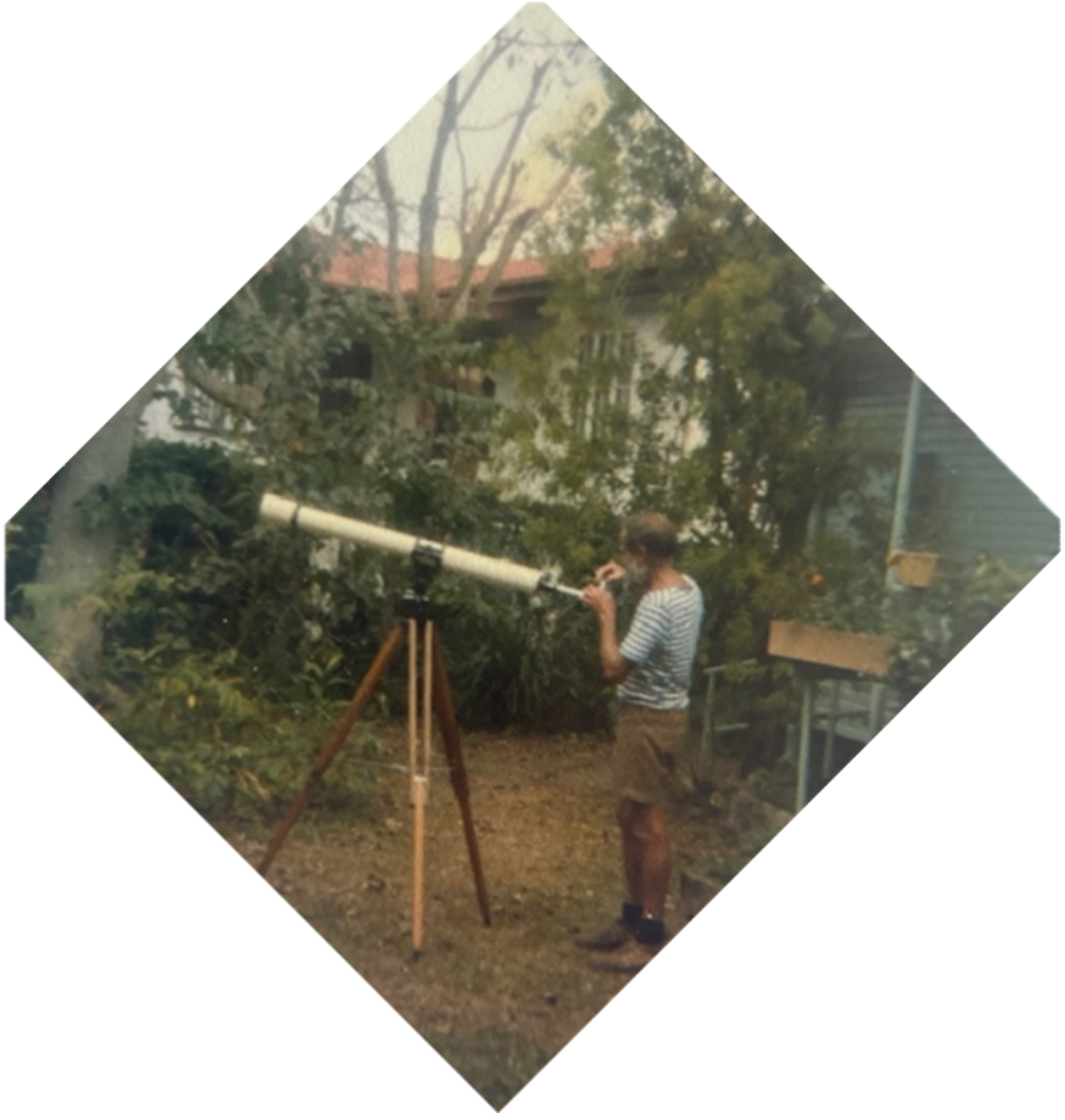

**Figure 6: Ellis with a telescope at Karunda, Queensland, ca 1980** (Ellis family collection)

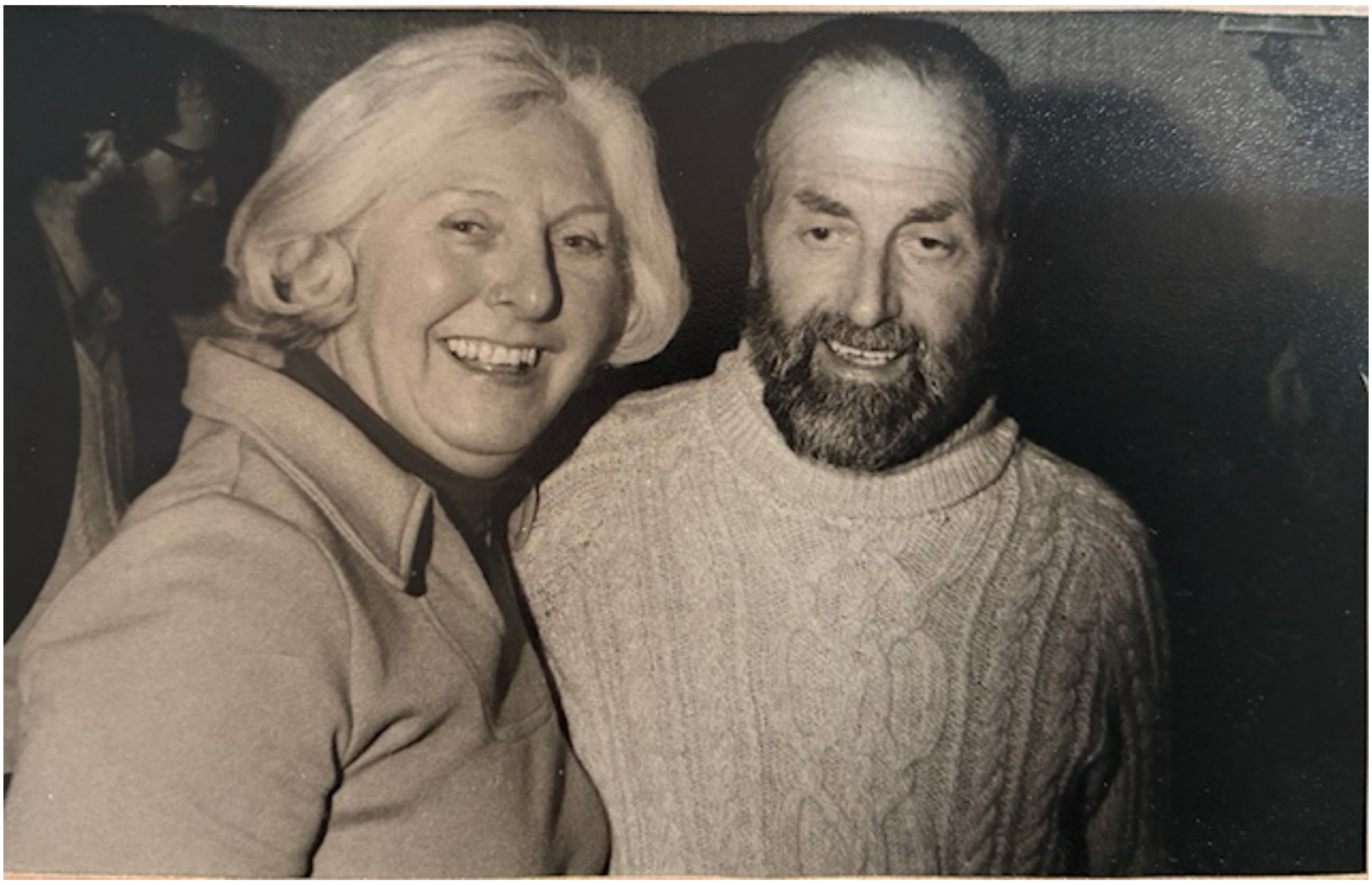

**Figure 7: Gordon and Joan Ellis 1975** (Ellis family collection)

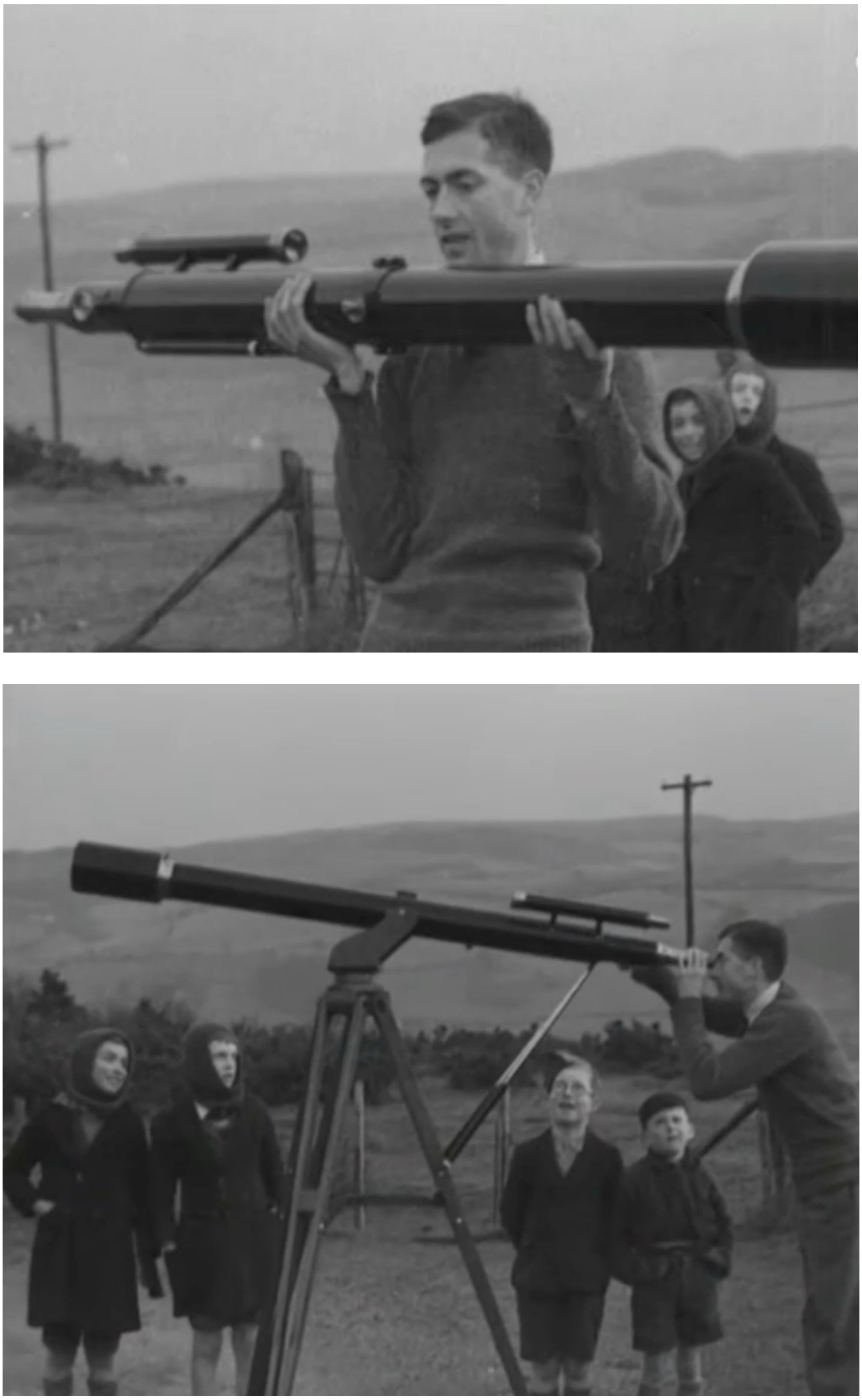

**Figure 8: Ellis and his 4-inch (10 cm) Cooke refractor at Bryn Pydew**. (a) – top - Ellis carrying the tube to the observing field (b) – bottom the telescope set up ready to observe (Ellis family collection)

# British Astronomical Association Circular

No. 231 1942 November 14

## *DISCOVERY OF A NOVA.*

A telegram from *Lund* announces the discovery of a *Nova*, Magnitude 2, by *Finsler* and *Nakahara*. It is about $5^\circ$ North of Zeta Puttis. The telegram is dated November 13, but the time of discovery is not given. Before receiving the telegram a telephoned message was sent to Greenwich Observatory by Mr. *T. Ellis*, of Llandudno Junction, announcing that he had discovered the *Nova* on November $13^d$ $4^h$ $25^m$ U.T., its approximate position being R.A. $8^h$ $10^m$, Dec. $-34^\circ$. The *Nova* crosses the Meridian about $4^h$ $30^m$ U.T., and at the latitude of Greenwich has an altitude less than $5^\circ$.

M. DAVIDSON.

Holy Trinity Vicarage,
Canning Town, E.16.

**Figure 9: BAA *Circular* No. 231 issued on 14 November 1942** (13)

Note the misspelling of Puppis as Puttis in the third line

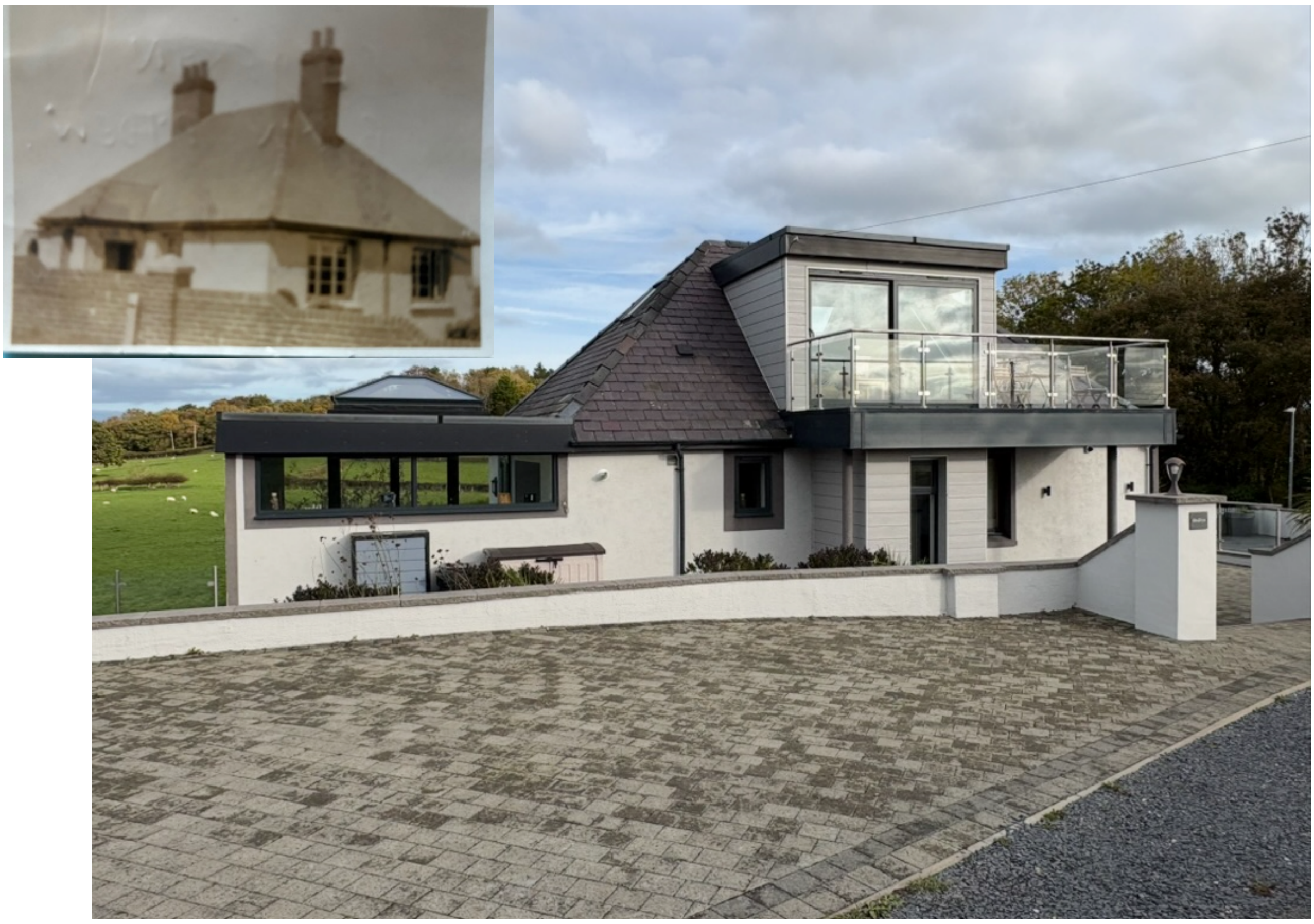

**Figure 10: Blodfryn cottage, Bryn Pydew. Main image: October 2026** (Jeremy Shears). **Inset: the original cottage at the time Ellis lived there** (Ellis family collection)

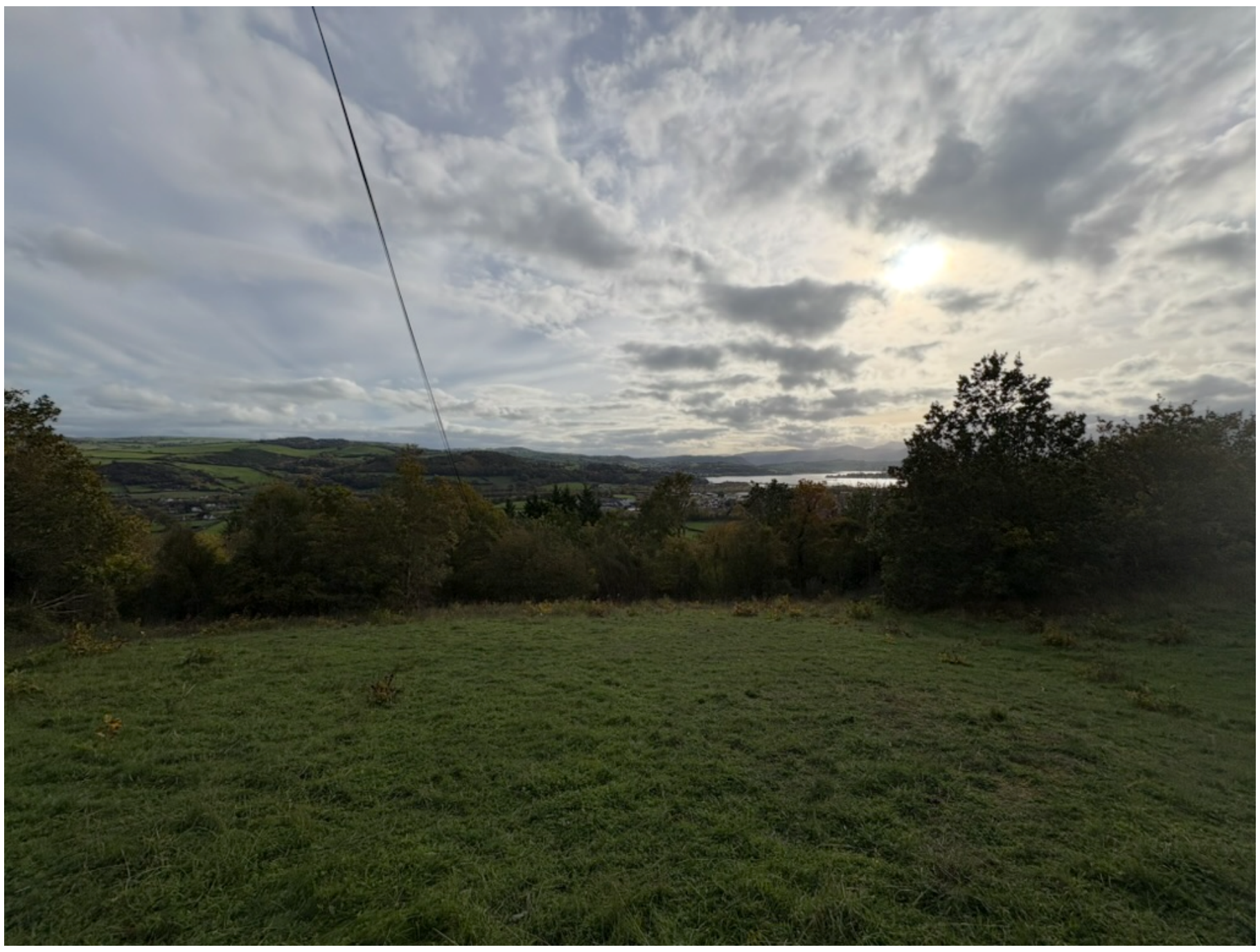

**Figure 11: View from the grassy area opposite Blodfryn with the River Conwy in the distance, October 2026** (Jeremy Shears)

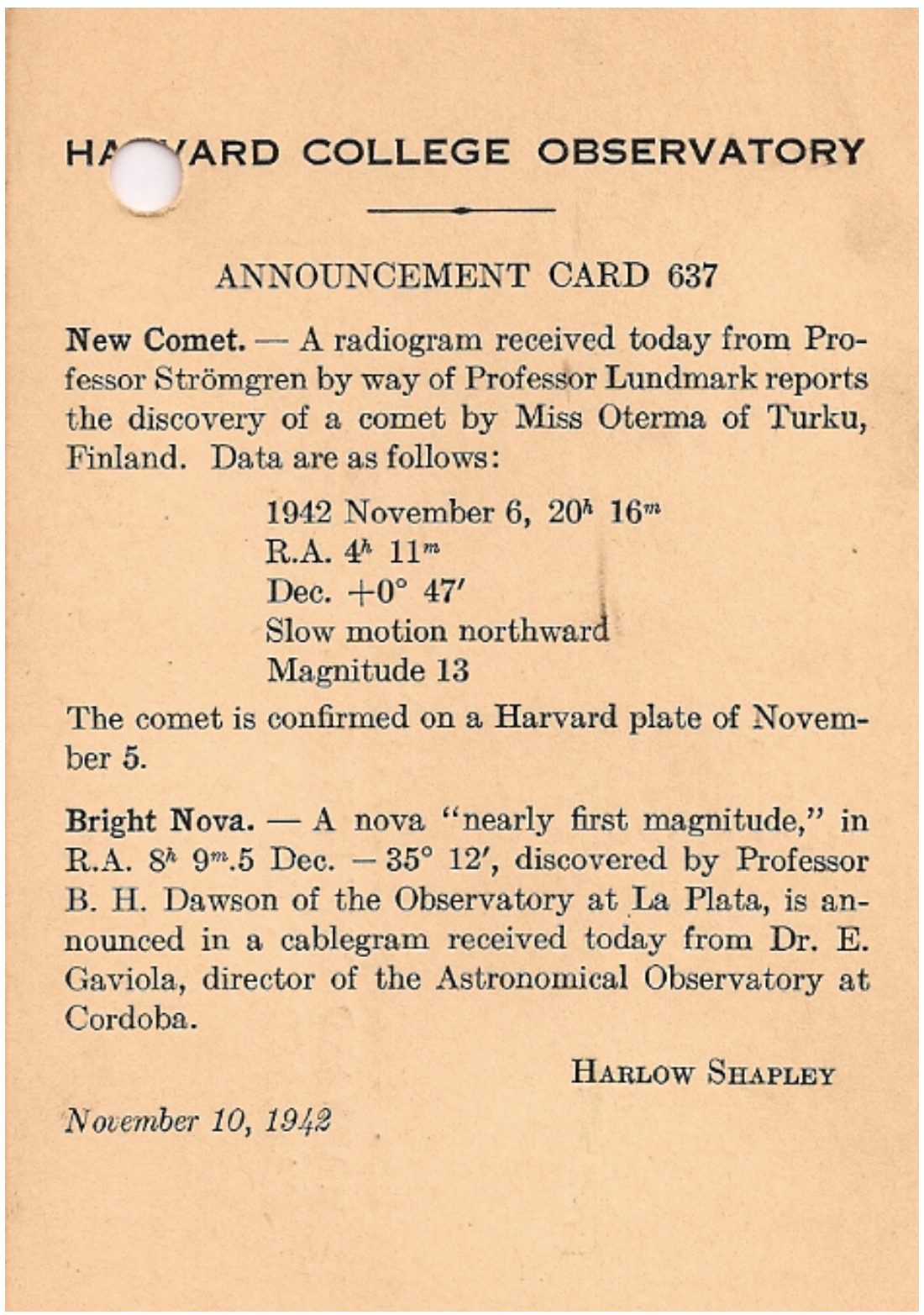

**HARVARD COLLEGE OBSERVATORY**

ANNOUNCEMENT CARD 637

**New Comet.** — A radiogram received today from Professor Strömgren by way of Professor Lundmark reports the discovery of a comet by Miss Oterma of Turku, Finland. Data are as follows:

1942 November 6, $20^h\ 16^m$<br>
R.A. $4^h\ 11^m$<br>
Dec. $+0°\ 47'$<br>
Slow motion northward<br>
Magnitude 13

The comet is confirmed on a Harvard plate of November 5.

**Bright Nova.** — A nova “nearly first magnitude,” in R.A. $8^h\ 9^m.5$ Dec. $-35°\ 12'$, discovered by Professor B. H. Dawson of the Observatory at La Plata, is announced in a cablegram received today from Dr. E. Gaviola, director of the Astronomical Observatory at Cordoba.

HARLOW SHAPLEY

*November 10, 1942*

**Figure 12: Harvard College Observatory Announcement Card 637** (26)

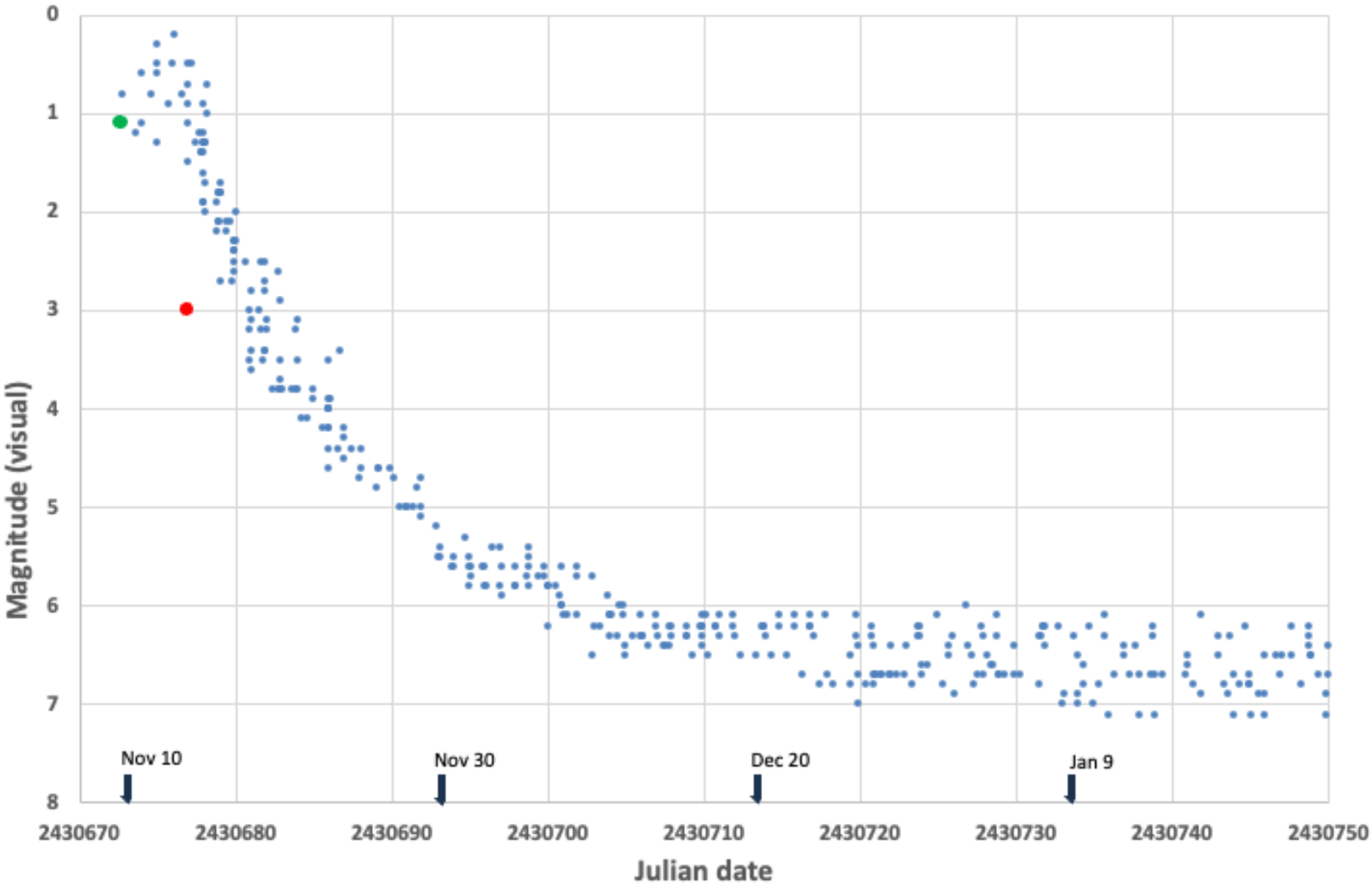

**Figure 13: Light curve of CP Pup during December 1942 and January 1943**

Ellis’s independent discovery observation is the red point and Dawson’s is green. Data from the AAVSO International Database and reference (25)